\documentclass{article}
\usepackage[round,authoryear]{natbib}
\usepackage[dblblindworkshop, final]{neurips_2026}
\workshoptitle{Sim2Science: ML with Imperfect Scientific Models}
\usepackage[utf8]{inputenc}
\usepackage[T1]{fontenc}
\usepackage[colorlinks,citecolor=blue!50!black,linkcolor=blue!50!black,urlcolor=blue!50!black]{hyperref}
\usepackage{url}
\usepackage{booktabs}
\usepackage{amsfonts}
\usepackage{nicefrac}
\usepackage{microtype}
\usepackage{xcolor}
\usepackage{graphicx}
\usepackage{array}
\usepackage{amsmath,amssymb,amsthm}
\usepackage{algorithm}
\usepackage{algpseudocode}

\algrenewcommand{\algorithmicprocedure}{\textsc{Procedure}}  
\algrenewtext{EndProcedure}{\textsc{End Procedure}}
\algrenewcommand{\textproc}{\textbf}  
\algnewcommand{\Input}[1]{\Statex\hspace{\algorithmicindent}\textit{Input:} #1}
\algnewcommand{\Output}[1]{\Statex\hspace{\algorithmicindent}\textit{Output:} #1}
\usepackage[capitalize,noabbrev]{cleveref}
\makeatletter\renewcommand{\theHALG@line}{\thealgorithm.\arabic{ALG@line}}\makeatother  
\newtheorem{proposition}{Proposition}
\theoremstyle{definition}
\newtheorem{remark}{Remark}
\newcommand{\E}{\mathbb{E}}
\newcommand{\TV}{d_{\mathrm{TV}}}
\newcommand{\KL}{\mathrm{KL}}
\newcommand{\nhf}{n_{\mathrm{HF}}}
\newcommand{\nlf}{n_{\mathrm{LF}}}
\newcommand{\xl}{x_{\mathrm{L}}}
\newcommand{\xh}{x_{\mathrm{H}}}
\newcommand{\pl}{p_{\mathrm{L}}}
\newcommand{\ph}{p_{\mathrm{H}}}
\newcommand{\pr}{p_{\mathrm{SRC}}}

\title{Amortised Multifidelity Neural Posterior Estimation\\ via Stochastic Residual Correction}

\author{%
  Thanh-Long Vu$^{1,2,*}$\qquad Minh-Long Nguyen$^{1,*}$\qquad Huy-Nhat-Minh Nguyen$^{1}$\\
  \textbf{Christopher Drovandi}$^{1}$\qquad \textbf{David J. Warne}$^{1}$\\[4pt]
  $^{1}$School of Mathematical Sciences, Queensland University of Technology, Brisbane, Australia\\
  $^{2}$Department of Engineering, University of Cambridge, UK\qquad $^{*}$Equal contribution
}

\begin{document}
\maketitle

\begin{abstract}
Neural posterior estimation (NPE) enables amortised Bayesian inference for models that are only available through simulation, but its practical applicability can be limited by the computational cost of high-fidelity simulators. Recent work in multifidelity NPE (MF-NPE) has shown that inexpensive low-fidelity simulations can be combined with limited high-fidelity simulations to reduce the computational cost of simulation-based inference. We consider the setting of coupled stochastic simulators, where low- and high-fidelity simulations share common stochastic variation, and propose SRC-MF-NPE, a two-stage stochastic residual correction approach that first learns the low-to-high-fidelity residual from coupled simulations and then uses the learned correction to generate synthetic high-fidelity training data for amortised NPE. We show that its posterior error, in total variation distance, is controlled by the NPE error on synthetic data and the residual-model error relative to the true residual, which can be reduced separately. On two benchmark examples, under matched high-fidelity simulation budgets, SRC-MF-NPE is competitive with existing MF-NPE methods.
\end{abstract}


\section{Introduction}

Simulation-based inference (SBI) constructs posterior distributions when the likelihood $p(x\mid\theta)$, where $x$ and $\theta$ denote the observed data and model parameters, respectively, is unavailable or computationally intractable, but
samples can be generated from the corresponding stochastic simulator \citep{beaumont2002approximate,sisson2018handbook}. Given a prior $\theta\sim p(\theta)$, SBI generates training pairs $(\theta^*,x^*)$ by sampling $\theta^*\sim p(\theta)$
and then simulating $x^*\sim p(x\mid\theta^*)$, without requiring evaluation of the likelihood. Neural posterior estimation \citep[NPE;][]{papamakarios2016fast,greenberg2019automatic,cranmer2020frontier} is a prominent SBI approach
that directly learns a conditional density estimator $q_\phi(\theta\mid x)$ from these simulated pairs, providing amortised posterior inference for new observations. However, constructing a training set that yields an accurate approximation can require a large number of simulations, making NPE prohibitively expensive when
high-fidelity (HF) simulations are computationally costly. Multifidelity (MF) methods reduce this cost by leveraging a cheap low-fidelity (LF) simulator alongside a limited number of HF simulations to correct the LF approximation toward
the HF target. These methods have been successfully applied across optimisation, uncertainty quantification, and
inference \citep{peherstorfer2016optimal}, including recent applications to likelihood-free inference
\citep{prescott2020multifidelity,prescott2021multifidelity}. For stochastic simulators, shared randomness provides a
natural way to couple LF and HF simulations, yielding paired outputs with low-variance discrepancies
\citep{giles2008multilevel,anderson2012efficient,anderson2012multilevel,lester2016extending,steele2025simulation}. However, exploiting such coupled simulations to learn stochastic corrections for NPE remains relatively underexplored.

\subsection{Contributions}

Our main contributions are summarised as follows:
\begin{itemize}
\item We propose MF-NPE via Stochastic Residual Correction (SRC-MF-NPE, or SRC for short), a two-stage method that learns the stochastic
LF-HF residual from coupled simulations and uses it to generate synthetic HF data for amortised NPE.
\item We provide the rationale for SRC and establish its theoretical properties, including a total variation (TV) bound
on the posterior error relative to the HF posterior.
\item We demonstrate competitive posterior inference against single-fidelity and multifidelity baselines under a fixed
simulation budget.
\end{itemize}

\section{Related work}\label{sec:related}

\paragraph{Simulation-based inference.} Classical SBI approaches include approximate Bayesian computation (ABC), which compares simulated and observed data through summary statistics or discrepancy measures \citep{beaumont2002approximate,drovandi2011likelihood,sisson2018handbook}, and synthetic likelihood methods, which approximate the likelihood of summary statistics, typically with a Gaussian model
\citep{price2018bayesian,an2019accelerating,frazier2023bayesian}. ABC can be simulation-intensive and sensitive to summary statistics and acceptance thresholds, while synthetic likelihood may be inaccurate when its distributional assumptions are misspecified \citep{frazier2023bayesian}. More recently, neural SBI methods such as NPE and sequential NPE (SNPE) learn the posterior directly from simulated parameter-data pairs using neural conditional density estimators (NCDEs), including mixture density networks and conditional normalising flows
\citep{rezende2015variational,winkler2019learning,durkan2019neural}, enabling efficient likelihood-free inference
\citep{papamakarios2016fast,greenberg2019automatic,cranmer2020frontier,frazier2024statistical}. Many recent extensions
have further improved the efficiency of neural SBI and its robustness under model misspecification
\citep{ward2022robust,wang2024preconditioned,kelly2025simulation,kelly2026preconditioned}.

\paragraph{Multifidelity Monte Carlo.} Multifidelity methods combine information from LF and HF simulators to
improve inference efficiency while still targeting the HF posterior \citep{anderson2012multilevel,peherstorfer2016optimal,peherstorfer2018survey}. In SBI, multifidelity approaches have primarily been developed for ABC \citep{warne2018multilevel,prescott2020multifidelity,prescott2021multifidelity,
warne2022multifidelity,prescott2024efficient}, while more recent work has extended this idea to NPE. Existing MF-NPE methods introduce LF-HF correction through posterior fine-tuning \citep{krouglova2026multifidelity}, a multilevel Monte Carlo (MLMC)-style training objective \citep{hikida2026multilevel}, or parameter-space posterior transport \citep{kim2026bridged}. Coupling between LF and HF simulations can further reduce the variance of their discrepancy, closely related to the coupling principles underlying MLMC
\citep{giles2008multilevel,anderson2012efficient,anderson2012multilevel,giles2015multilevel}; however, this remains generally underexplored in existing MF-NPE work. In contrast, SRC-MF-NPE learns the stochastic LF-HF discrepancy in data space from coupled simulations and uses it to generate synthetic HF observations for standard NPE, particularly when LF-HF coupling is naturally available and efficient.

\section{Methodology}\label{sec:method}

We consider Bayesian inference for a model with an expensive HF simulator and a cheaper LF simulator. Let
\begin{equation}\label{eq:model}
\theta\sim p(\theta),\qquad \xl\sim \pl(x\mid\theta),\qquad \xh\sim \ph(x\mid\theta)\equiv p(x\mid\theta),
\end{equation}
where the HF simulator defines the target posterior $p(\theta\mid x_{\mathrm{obs}})\propto\ph(x_{\mathrm{obs}}\mid\theta)\, p(\theta)$. Our method exploits coupled LF-HF simulations while preserving the marginal distributions of both simulators (see \cref{app:examples} for more details) to learn the cross-fidelity discrepancy and construct an inexpensive stochastic approximation to the HF simulator.

\begin{algorithm}[t]
\small
\caption{Two-stage MF-NPE via stochastic residual correction}\label{alg:src}
\begin{algorithmic}[1]
\Require prior $p(\theta)$; LF simulator $\pl$; HF simulator $\ph(x\mid\theta)$; coupled simulator
$p_{\mathrm{coup}}(\xl,\xh\mid\theta)$; number of coupled simulations $N_{\mathrm{SRC}}$; number of LF simulations $N_{\mathrm{NPE}}$
\Ensure posterior approximation $q_\eta(\theta\mid x_{\mathrm{obs}})$
\Statex \Comment{Stage 1: learn the stochastic residual correction}
\For{$j=1,\dots,N_{\mathrm{SRC}}$}
\State Sample $\theta_j\sim p(\theta)$
\State Generate coupled simulations $(x_{\mathrm L,j},x_{\mathrm H,j})\sim p_{\mathrm{coup}}(\cdot,\cdot\mid\theta_j)$
\State Compute residual $\Delta_{x,j}\leftarrow x_{\mathrm H,j}-x_{\mathrm L,j}$
\EndFor
\State Train NCDE $q_\psi(\Delta_x\mid\xl,\theta)$ on $\{(\Delta_{x,j},x_{\mathrm L,j},\theta_j)\}_{j=1}^{N_{\mathrm{SRC}}}$
\Statex \Comment{Stage 2: generate synthetic HF data and train NPE}
\For{$i=1,\dots,N_{\mathrm{NPE}}$}
\State Sample $\theta_i^*\sim p(\theta)$
\State Generate LF simulation $x_{\mathrm L,i}^*\sim\pl(\cdot\mid\theta_i^*)$
\State Sample residual $\Delta_{x,i}^*\sim q_\psi(\cdot\mid x_{\mathrm L,i}^*,\theta_i^*)$
\State Construct synthetic HF observation $x_{\mathrm H,i}^*\leftarrow x_{\mathrm L,i}^*+\Delta_{x,i}^*$
\EndFor
\State Train amortised NPE $q_\eta(\theta\mid\xh)$ on $\{(\theta_i^*,x_{\mathrm H,i}^*)\}_{i=1}^{N_{\mathrm{NPE}}}$
\State \Return $q_\eta(\theta\mid x_{\mathrm{obs}})$
\end{algorithmic}
\end{algorithm}

\subsection{Stochastic residual correction}

The joint distribution induced by the coupled LF and HF simulators gives
\begin{equation}\label{eq:joint}
p(\theta\mid\xh)\propto p(\theta)\int \pl(\xl\mid\theta)\,p_{\mathrm{coup}}(\xh\mid\xl,\theta)\,d\xl .
\end{equation}
We model the stochastic discrepancy between the two fidelities through the residual $\Delta_x=\xh-\xl$, so that
$p_{\mathrm{coup}}(\xh\mid\xl,\theta)=\pr(\Delta_x\mid\xl,\theta)$. Therefore,
\begin{equation}\label{eq:marginal}
p(\theta\mid\xh)\propto p(\theta)\int \pl(\xl\mid\theta)\,\pr(\Delta_x\mid\xl,\theta)\,d\xl .
\end{equation}
Here, the prior $p(\theta)$ and LF simulator $\pl(\xl\mid\theta)$ are assumed to be readily available at low computational cost; the remaining term $\pr(\Delta_x\mid\xl,\theta)$ characterises the stochastic discrepancy between the two fidelities. If $\pr(\Delta_x\mid\xl,\theta)$ were known exactly, an HF sample could be generated by first simulating
\begin{equation}\label{eq:sample}
x_{\mathrm L}^*\sim \pl(\xl\mid\theta),\qquad \Delta_x^*\sim\pr(\Delta_x\mid x_{\mathrm L}^*,\theta),
\end{equation}
and then computing
\begin{equation}\label{eq:synthetic}
x_{\mathrm H}^*=x_{\mathrm L}^*+\Delta_x^* .
\end{equation}
As a result, direct HF simulation can be replaced by a cheap LF simulation followed by a stochastic residual correction. This motivates our two-stage SRC-MF-NPE procedure (\cref{alg:src}). First, we learn the LF-HF discrepancy from a relatively small number of coupled simulations; second, we combine the learned residual model with abundant LF simulations to generate synthetic HF observations for training an amortised NPE.

In this work, a single residual sample is drawn per $(\xl,\theta)$ pair. Multiple residual samples could provide
additional variability in the synthetic HF training data, but are not considered here.

\subsection{Approximation error}\label{sec:theory}

Let $\TV(f,g)=\frac12\int|f(z)-g(z)|\,dz$ be the total variation distance between two densities, let
$\tilde p(x\mid\theta)=\int\pl(\xl\mid\theta)\,q_\psi(x-\xl\mid\xl,\theta)\,d\xl$ be the likelihood of the synthetic HF data, $m(x)=\int p(\theta)\,\ph(x\mid\theta)\,d\theta$ and $\tilde m(x)=\int p(\theta)\,\tilde p(x\mid\theta)\,d\theta$ the densities of HF and synthetic data, and $p(\theta\mid x)$ and $\tilde p(\theta\mid x)=p(\theta)\,\tilde p(x\mid\theta)/\tilde m(x)$ the two posteriors.

\begin{proposition}[Approximation error]\label{prop:src}
If $q_\psi=\pr$, then $\tilde p(x\mid\theta)=\ph(x\mid\theta)$ and $\tilde p(\theta\mid x)=p(\theta\mid x)$, so SRC targets the exact HF posterior. For any trained $q_\psi$ and $q_\eta$,
\begin{gather}
\int m(x)\,\TV\big(q_\eta(\cdot\mid x),p(\cdot\mid x)\big)\,dx\le\epsilon_{\mathrm{NPE}}+2\,\epsilon_{\mathrm{SRC}},
\label{eq:bound}\\
\epsilon_{\mathrm{SRC}}=\iint p(\theta)\,\pl(\xl\mid\theta)\,\TV\big(q_\psi(\cdot\mid\xl,\theta),\pr(\cdot\mid\xl,\theta)\big)
\,d\xl\,d\theta,\nonumber\\
\epsilon_{\mathrm{NPE}}=\int\tilde m(x)\,\TV\big(q_\eta(\cdot\mid x),\tilde p(\cdot\mid x)\big)\,dx.\nonumber
\end{gather}
\end{proposition}

The left side of \eqref{eq:bound} averages the distance between the NPE and the HF posterior over $\theta$ from the prior and $x$ from the HF simulator. The residual-model error $\epsilon_{\mathrm{SRC}}$, relative to the true residual distribution, shrinks with more coupled simulations and a better residual model; the NPE error $\epsilon_{\mathrm{NPE}}$, relative to the posterior of the synthetic data, with more LF simulations and a better NPE.

\Cref{app:proof} gives the proof and the corresponding bound $\epsilon_{\mathrm{NLE}}+\epsilon_{\mathrm{SRC}}$ for neural likelihood estimation \citep[NLE;][]{papamakarios2019sequential} (SRC-MF-NLE). The bound is informative only when the residual has a density, which fails when part of the HF output is a deterministic function of $(\xl,\theta)$, as in OU.

\begin{remark}[Advantage from lower learning complexity]\label{rem:complexity}
An alternative is to learn the full HF simulator $\ph(\xh\mid\theta)$ from limited HF simulations and use the surrogate to generate synthetic HF observations for NPE. In contrast, SRC only learns the LF-HF residual
$\pr(\Delta_x\mid\xl,\theta)$. Thus, SRC can be advantageous when the residual is easier to learn accurately than the full HF simulator, yielding a smaller propagated error $2\,\epsilon_{\mathrm{SRC}}$ in \cref{prop:src}.
\end{remark}

\subsection{Residual models}\label{sec:residual}

In this work, we consider two residual models $q_\psi$ for stage 1 of \cref{alg:src}: SRC-GP and SRC-NPE (\cref{app:methods}). SRC is not limited to these; in practice, any conditional density estimator of the residual could be used.

\paragraph{Gaussian-process residual (SRC-GP).} With few coupled simulations, we model the residual
as $\Delta_x=h(u)+\varepsilon$ with $\varepsilon\sim\mathcal N(0,S)$, where $u$ stacks the standardised LF output and the rescaled parameter. The mean $h$ is the posterior mean of a Gaussian process \citep{rasmussen2006gaussian} with a squared-exponential plus linear kernel, whose length scale is fixed by the median heuristic and whose other hyperparameters maximise the marginal likelihood. Because a flexible mean can interpolate the training residuals, we estimate the full covariance $S$ from leave-one-out (LOO) residuals with Ledoit--Wolf shrinkage \citep{ledoit2004well}.

\paragraph{Flow residual (SRC-NPE).} SRC-GP assumes that the residual scatters around the Gaussian-process mean with the same Gaussian noise for every $(\xl,\theta)$. SRC-NPE keeps the mean $h$ but replaces this noise model with a learned conditional density: with $S=CC^\top$, it fits a density $q_\xi(w\mid u)$ to the leave-one-out residuals whitened by $S$, $w_j=C^{-1}\{\Delta_{x,j}-h_{-j}(u_j)\}$, where $h_{-j}$ is the mean fitted without pair $j$, and draws a synthetic residual as $\Delta_x^*=h(u)+Cw$ with $w\sim q_\xi(\cdot\mid u)$. The density is a small conditional masked autoregressive flow \citep{papamakarios2017masked}, or a mixture density network for the toggle-switch example (\cref{sec:experiments}). The density $q_\xi(w\mid u)$ starts as the standard normal (the MDN close to it), so that SRC-NPE initially coincides with SRC-GP, and is trained by maximum likelihood with early stopping on 20\% of the coupled simulations. With few coupled simulations it therefore stays close to SRC-GP; with more, it can also capture noise that depends on $(\xl,\theta)$ or is not Gaussian.

\begin{figure}[!t]
\centering
\includegraphics[width=\textwidth]{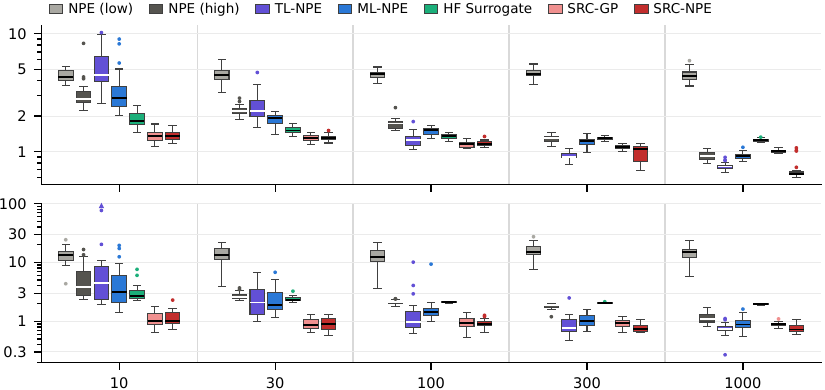}
\caption{KL divergence from the gold standard (log scale) of NPE for OU (top) and of NLE for the toggle switch (bottom). Groups of boxes: $\nhf=10,\dots,1000$, with $\nlf=10^4$; one box per method over 20 replicates; triangles: values above 100.}
\label{fig:box}
\end{figure}

\section{Experiments}\label{sec:experiments}

\paragraph{Design.} We use two of the examples of \citet{hikida2026multilevel}, each with an exact or Monte Carlo gold standard (\cref{tab:settings}). The first is a posterior estimation problem, in which every method is an NPE: an Ornstein--Uhlenbeck (OU) process observed at five times ($d_\theta=3$, $d_x=5$). The second, a toggle switch with a single reading ($d_\theta=7$, $d_x=1$), is a likelihood estimation problem. Here, every method, including the second stage of SRC, estimates $q(x\mid\theta)$ by NLE.

We compare SRC methods with NPE trained on LF or HF simulations only, denoted NPE (low) and NPE (high), ML-NPE \citep{hikida2026multilevel}, TL-NPE \citep{krouglova2026multifidelity}, and HF Surrogate, the same NPE trained on draws from a Gaussian-process surrogate of the HF simulator, the alternative of \cref{rem:complexity}. All methods use the networks of \citet{hikida2026multilevel} and the same early-stopping rule
(\cref{app:methods}). For simplicity, we use NPE-based method names, even when stage 2 trains an NLE.

For an HF budget $\nhf\in\{10,30,100,300,1000\}$, SRC uses $N_{\mathrm{SRC}}=\nhf$ coupled simulations and $N_{\mathrm{NPE}}=\nlf+\nhf$ LF simulations with $\nlf=10^4$, the same simulations as ML-NPE and TL-NPE, over 20 replicates and 50 test cases per example.

\paragraph{Results.} With 10 or 30 HF simulations, SRC attains the smallest median KL divergence on both examples (\cref{fig:box}). TL-NPE improves the fastest as the number of HF simulations grows; from 100 HF simulations onwards, its median KL divergence is lower than that of SRC-NPE only on OU with 300 HF simulations. By median KL divergence, ML-NPE improves on NPE (high) in most settings, but not on SRC-NPE in any, and SRC-GP improves on HF Surrogate at every budget on both examples.

\Cref{app:hikida} reports ML-NPE with the fixed number of epochs of \citet{hikida2026multilevel}.

\section{Conclusion}

We proposed SRC-MF-NPE, a two-stage multifidelity approach that learns the stochastic LF-HF residual from coupled
simulations and uses it to construct synthetic HF training data for amortised NPE. Under strong LF-HF coupling, the residual may have lower learning complexity than the full HF distribution, allowing limited HF simulations to be used more efficiently. In our two examples, SRC is competitive with multilevel and transfer-learning NPE throughout and most accurate when HF simulations are scarce.

Several limitations remain, including the reliance on sufficiently strong LF-HF coupling and the challenge of learning residuals in high-dimensional data spaces. Our experiments are also limited to simple benchmark examples with low-dimensional data, and more complex simulators remain to be tested. Future work could extend SRC-MF-NPE to sequential NPE and investigate learning the discrepancy in a lower-dimensional summary-statistic space, potentially with jointly learned summaries, to improve scalability.

\newpage
\begin{ack}
The project is supported by the Australian Research Council (ARC). DJW is supported by an ARC Discovery Early Career Researcher Award (DE250100396). CD was supported by an ARC Future Fellowship (FT210100260). DJW and CD acknowledge support from the ARC Centre of Excellence for the Mathematical Analysis of Cellular Systems (CE230100001). CD and DJW were also supported by the ARC Discovery Project DP260101525. MLN was supported by a QUT Postgraduate Research Award. We thank the Centre for Data Science at QUT for its support.
\end{ack}

\section*{Conflict of interest}

The authors declare no conflict of interest.

\bibliographystyle{plainnat}
\bibliography{references}

\appendix
\crefalias{section}{appendix}

\section{Proof of \texorpdfstring{\cref{prop:src}}{Proposition 1}}\label{app:proof}

We assume that the coupling is valid, so that the LF and HF outputs of a coupled run have the distributions of the two separate simulators, and that all distributions have densities; $q_\psi$ and $q_\eta$ are fixed after training. We use the densities defined before \cref{prop:src}, and by \eqref{eq:marginal} the HF likelihood is
$\ph(x\mid\theta)=\int\pl(\xl\mid\theta)\,\pr(x-\xl\mid\xl,\theta)\,d\xl$. We also write
$\pi(\theta,x)=p(\theta)\,\ph(x\mid\theta)=m(x)\,p(\theta\mid x)$ and
$\tilde\pi(\theta,x)=p(\theta)\,\tilde p(x\mid\theta)=\tilde m(x)\,\tilde p(\theta\mid x)$ for the joint densities of the parameters and the HF or the synthetic data.

\emph{Exact residual model.} If $q_\psi=\pr$, the integrals that define $\tilde p(x\mid\theta)$ and $\ph(x\mid\theta)$ are the same,
so $\tilde\pi=\pi$, $\tilde m=m$ and $\tilde p(\theta\mid x)=p(\theta\mid x)$.

\emph{TV bound between the synthetic and HF joint distributions.} Writing out the two joint densities,
\begin{align}
&\frac12\iint\big|\tilde\pi(\theta,x)-\pi(\theta,x)\big|\,dx\,d\theta\nonumber\\
&\quad=\frac12\iint p(\theta)\,\Big|\int\pl(\xl\mid\theta)\big\{q_\psi(x-\xl\mid\xl,\theta)
-\pr(x-\xl\mid\xl,\theta)\big\}\,d\xl\Big|\,dx\,d\theta\nonumber
\\
&\quad\le\frac12\iint p(\theta)\,\int\Big|\pl(\xl\mid\theta)\big\{q_\psi(x-\xl\mid\xl,\theta)
-\pr(x-\xl\mid\xl,\theta)\big\}\Big|\,d\xl\,dx\,d\theta\nonumber\\
&\quad = \frac12\iint p(\theta)\,\int\Big|\pl(\xl\mid\theta)\big\{q_\psi(x-\xl\mid\xl,\theta)
-\pr(x-\xl\mid\xl,\theta)\big\}\Big|\,dx\,d\xl\,d\theta\nonumber\\
&\quad = \iint p(\theta)\,\pl(\xl\mid\theta)\,\frac12\int\big|q_\psi(x-\xl\mid\xl,\theta)
-\pr(x-\xl\mid\xl,\theta)\big|\,dx\,d\xl\,d\theta\nonumber\\
&\quad=\iint p(\theta)\,\pl(\xl\mid\theta)\,\TV\big(q_\psi(\cdot\mid\xl,\theta),\pr(\cdot\mid\xl,\theta)\big)\,
d\xl\,d\theta=\epsilon_{\mathrm{SRC}}.\label{eq:pjoint}
\end{align}

The inequality is the triangle inequality for integrals, which moves the absolute value inside the integral over $\xl$; the order of the integrals over $x$ and $\xl$ can then be exchanged by Tonelli's theorem as the
integrand is non-negative. The last equality substitutes $\Delta_x=x-\xl$ in the integral over $x$, which gives the total variation distance between the two residual densities.

\emph{TV bound between the synthetic and HF data distributions.} By the triangle inequality for integrals,
$|\tilde m(x)-m(x)|=\big|\int\{\tilde\pi(\theta,x)-\pi(\theta,x)\}\,d\theta\big|\le\int|\tilde\pi(\theta,x)-\pi(\theta,x)|\,d\theta$,
so that, by \eqref{eq:pjoint},
\begin{equation}\label{eq:pdata}
\frac12\int\big|\tilde m(x)-m(x)\big|\,dx\le\epsilon_{\mathrm{SRC}}.
\end{equation}

\emph{TV bound on the SRC-MF-NPE error.} Writing out the error,
\begin{align*}
&\int m(x)\,\TV\big(q_\eta(\cdot\mid x),p(\cdot\mid x)\big)\,dx\\
&\quad=\int m(x)\,\frac12\int\big|q_\eta(\theta\mid x)-p(\theta\mid x)\big|\,d\theta\,dx\\
&\quad=\frac12\iint\big|m(x)\,q_\eta(\theta\mid x)-m(x)\,p(\theta\mid x)\big|\,d\theta\,dx\\
&\quad=\frac12\iint\big|m(x)\,q_\eta(\theta\mid x)-\pi(\theta,x)\big|\,d\theta\,dx\\
&\quad=\frac12\iint\Big|\big\{m(x)-\tilde m(x)\big\}\,q_\eta(\theta\mid x)
+\big\{\tilde m(x)\,q_\eta(\theta\mid x)-\tilde\pi(\theta,x)\big\}\\
&\hspace{9em}+\big\{\tilde\pi(\theta,x)-\pi(\theta,x)\big\}\Big|\,d\theta\,dx\\
&\quad\le\frac12\iint\big|m(x)-\tilde m(x)\big|\,q_\eta(\theta\mid x)\,d\theta\,dx
+\frac12\iint\big|\tilde m(x)\,q_\eta(\theta\mid x)-\tilde\pi(\theta,x)\big|\,d\theta\,dx\\
&\qquad+\frac12\iint\big|\tilde\pi(\theta,x)-\pi(\theta,x)\big|\,d\theta\,dx\\
&\quad=\frac12\int \big|m(x)-\tilde m(x)\big| \int \,q_\eta(\theta\mid x)\,d\theta\,dx
+\frac12\iint\big|\tilde m(x)\,q_\eta(\theta\mid x)-\tilde m(x)\,\tilde p(\theta\mid x)\big|\,d\theta\,dx\\
&\qquad+\frac12\iint\big|\tilde\pi(\theta,x)-\pi(\theta,x)\big|\,d\theta\,dx\\
&\quad=\frac12\int\big|m(x)-\tilde m(x)\big|\,dx
+\int\tilde m(x)\,\TV\big(q_\eta(\cdot\mid x),\tilde p(\cdot\mid x)\big)\,dx\\
&\qquad+\frac12\iint\big|\tilde\pi(\theta,x)-\pi(\theta,x)\big|\,d\theta\,dx\\
&\quad\le\epsilon_{\mathrm{SRC}}+\epsilon_{\mathrm{NPE}}+\epsilon_{\mathrm{SRC}}.
\end{align*}
Here $m(x)$ moves inside the integral over $\theta$ and the absolute value because it does not depend on $\theta$ and is non-negative, and $\pi(\theta,x)=m(x)\,p(\theta\mid x)$. Adding and subtracting $\tilde m(x)\,q_\eta(\theta\mid x)$ and
$\tilde\pi(\theta,x)$ and applying the triangle inequality splits the error into three terms: the first is at most $\epsilon_{\mathrm{SRC}}$ by \eqref{eq:pdata}, since $\int q_\eta(\theta\mid x)\,d\theta=1$; the second is
$\epsilon_{\mathrm{NPE}}$ (by definition), since $\tilde\pi(\theta,x)=\tilde m(x)\,\tilde p(\theta\mid x)$; and the third is at most $\epsilon_{\mathrm{SRC}}$ by \eqref{eq:pjoint}.

\emph{TV bound on the SRC-MF-NLE error.} For SRC-MF-NLE, writing out the error,
\begin{align*}
&\int p(\theta)\,\TV\big(q_\eta(\cdot\mid\theta),\ph(\cdot\mid\theta)\big)\,d\theta\\
&\quad=\int p(\theta)\,\frac12\int\big|q_\eta(x\mid\theta)-\ph(x\mid\theta)\big|\,dx\,d\theta\\
&\quad=\frac12\iint\big|p(\theta)\,q_\eta(x\mid\theta)-\pi(\theta,x)\big|\,dx\,d\theta\\
&\quad=\frac12\iint\Big|\big\{p(\theta)\,q_\eta(x\mid\theta)-\tilde\pi(\theta,x)\big\}
+\big\{\tilde\pi(\theta,x)-\pi(\theta,x)\big\}\Big|\,dx\,d\theta\\
&\quad\le\frac12\iint\big|p(\theta)\,q_\eta(x\mid\theta)-\tilde\pi(\theta,x)\big|\,dx\,d\theta
+\frac12\iint\big|\tilde\pi(\theta,x)-\pi(\theta,x)\big|\,dx\,d\theta\\
&\quad=\int p(\theta)\,\TV\big(q_\eta(\cdot\mid\theta),\tilde p(\cdot\mid\theta)\big)\,d\theta
+\frac12\iint\big|\tilde\pi(\theta,x)-\pi(\theta,x)\big|\,dx\,d\theta\\
&\quad\le\epsilon_{\mathrm{NLE}}+\epsilon_{\mathrm{SRC}}.
\end{align*}
Here $p(\theta)$ moves inside the integral over $x$ and the absolute value because it does not depend on $x$ and is non-negative, with $\pi(\theta,x)=p(\theta)\,\ph(x\mid\theta)$ and $\tilde\pi(\theta,x)=p(\theta)\,\tilde p(x\mid\theta)$, and the inequality is the triangle inequality. The last bound uses \eqref{eq:pjoint}, with
$\epsilon_{\mathrm{NLE}}=\int p(\theta)\,\TV\big(q_\eta(\cdot\mid\theta),\tilde p(\cdot\mid\theta)\big)\,d\theta$ -- the error of the NLE on the synthetic data.

\section{Simulators and gold standards}\label{app:examples}

The simulators, priors and couplings are those of \citet{hikida2026multilevel} (\cref{tab:settings}); on the same random numbers, our simulators reproduce their code up to floating-point rounding. A coupled run drives the LF and HF simulators of the same parameter with the same random numbers, and an independent LF run draws its own. For each test case, a gold standard gives 2000 draws from the target (exact for the toggle switch; from a grid approximation for OU) and its normalised log density at each draw, which the KL estimator of
\cref{app:metrics} uses.

\begin{table}[h!]
\centering\small\renewcommand{\arraystretch}{1.25}
\caption{The two examples of \citet{hikida2026multilevel} used here. MC: Monte Carlo.}
\label{tab:settings}
\setlength{\tabcolsep}{5pt}
\begin{tabular}{lll}\toprule
 & OU & toggle switch \\\midrule
Estimated density & posterior $q(\theta\mid x)$, NPE & likelihood $q(x\mid\theta)$, NLE \\
Parameter $\theta$ & $(\gamma,\mu,\sigma)$ & 7 parameters \\
Data $x$ & 5 states of one path & one fluorescence reading \\
Dimensions $d_\theta$, $d_x$ & 3, 5 & 7, 1 \\
HF simulator & Euler, 100 steps & 300 steps \\
LF simulator & stationary law & 50 steps \\
Coupling & same noise & same uniforms \\
Gold standard & exact, on a grid & HF draws, MC density \\\bottomrule
\end{tabular}
\end{table}

\paragraph{Ornstein--Uhlenbeck process.} $\theta=(\gamma,\mu,\sigma)$ is uniform on
$[0.1,1]\times[0.1,3]\times[0.1,0.6]$. The HF run is the Euler--Maruyama path
$X_{i+1}=X_i+\gamma(\mu-X_i)\,\Delta+\sigma\sqrt{\Delta}\,\varepsilon_i$, $i=0,\dots,99$, with $X_0=2$, $\Delta=0.1$ and independent $\varepsilon_i\sim\mathcal N(0,1)$, observed at $(X_1,X_4,X_{11},X_{32},X_{100})$. For each observed $X_i$, the coupled LF run returns $\mu+\sigma\varepsilon_{i-1}/\sqrt{2\gamma}$, a draw from the stationary distribution $\mathcal N(\mu,\sigma^2/2\gamma)$ with the same noise.

\ifdefined\golddetail
\emph{Gold standard.} With $a=1-\gamma\Delta$, $X_k$ has mean $\mu+(X_0-\mu)a^{k}$, variance $v_k=\sigma^2\Delta(1-a^{2k})/(1-a^2)$ and $\mathrm{Cov}(X_k,X_{k'})=a^{k'-k}v_k$ for $k\le k'$, so the likelihood is Gaussian and exact. The prior is uniform on the box $\Theta=[0.1,1]\times[0.1,3]\times[0.1,0.6]$, so $p(\theta\mid x)\propto p(x\mid\theta)$ on $\Theta$, and the posterior is computed on a grid. Splitting a box into equal cells gives a grid, the set of the cell centres; the cell with centre $\vartheta$ is $\mathcal C_\vartheta=[\vartheta-\delta/2,\,\vartheta+\delta/2]$, where $\delta$ is the vector of cell widths, and intervals, minima and maxima of vectors are taken componentwise. The coarse grid $G_{\mathrm c}$ splits $\Theta$ into $40^3$ cells of widths $\delta_{\mathrm c}$. Its centres whose log likelihood
is within 30 of the largest,
\[
G_{\mathrm c}^*=\Big\{\vartheta\in G_{\mathrm c}:\ \log p(x\mid\vartheta)>\max_{\vartheta'\in G_{\mathrm c}}\log p(x\mid\vartheta')-30\Big\},
\]
define the region
\[
\mathcal R=\Theta\cap\Big[\min_{\vartheta\in G_{\mathrm c}^*}\vartheta-\tfrac32\delta_{\mathrm c},\
\max_{\vartheta\in G_{\mathrm c}^*}\vartheta+\tfrac32\delta_{\mathrm c}\Big],
\]
the smallest box that contains the cells of $G_{\mathrm c}^*$, enlarged by one cell width on each side and cut to
$\Theta$. The fine grid $G_{\mathrm f}$ splits $\mathcal R$ into $80^3$ cells, each of volume $|\mathcal C|$. Each centre gets the probability
\[
P(\vartheta)=\frac{p(x\mid\vartheta)}{\sum_{\vartheta'\in G_{\mathrm f}}p(x\mid\vartheta')},\qquad\vartheta\in G_{\mathrm f},
\]
and the gold posterior is the piecewise-constant density
\[
\hat p(\theta\mid x)=\frac{P(\vartheta)}{|\mathcal C|}\quad\text{for }\theta\in\mathcal C_\vartheta,\ \vartheta\in G_{\mathrm f},
\qquad\hat p(\theta\mid x)=0\quad\text{for }\theta\notin\mathcal R,
\]
which is the midpoint rule for $p(\theta\mid x)$ on $\mathcal R$. A gold draw picks $\vartheta\in G_{\mathrm f}$ with probability $P(\vartheta)$ and then $\theta\sim\mathcal U(\mathcal C_\vartheta)$; its gold log density is
$\log P(\vartheta)-\log|\mathcal C|$.
\else
\emph{Gold standard.} With $a=1-\gamma\Delta$, $X_k$ has mean $\mu+(X_0-\mu)a^{k}$, variance $v_k=\sigma^2\Delta(1-a^{2k})/(1-a^2)$ and
$\mathrm{Cov}(X_k,X_{k'})=a^{k'-k}v_k$ for $k\le k'$, so the likelihood is Gaussian and exact. The exact log posterior is evaluated on an $80\times80\times80$ grid over the box that holds its mass, found by a coarser $40\times40\times40$ pass over the prior box. The gold posterior is constant within each cell.
\fi

\paragraph{Toggle switch.} $\theta=(\alpha_1,\alpha_2,\beta_1,\beta_2,\mu,\sigma,\gamma)$ is uniform on
$[0.01,50]^2\times[0.01,5]^2\times[250,450]\times[0.01,0.5]\times[0.01,0.4]$. From $u_0=v_0=10$, for $t<T$,
\[
u_{t+1}\sim\mathrm{TN}\Big(u_t+\frac{\alpha_1}{1+v_t^{\beta_1}}-(1+0.03\,u_t),\,0.5\Big),\qquad
v_{t+1}\sim\mathrm{TN}\Big(v_t+\frac{\alpha_2}{1+u_t^{\beta_2}}-(1+0.03\,v_t),\,0.5\Big),
\]
and the reading is $x\sim\mathrm{TN}(\mu+u_T,\,\mu\sigma/u_T^{\gamma})$, clamped at 2000. Here
$\mathrm{TN}(\nu,\tau)=\nu+\tau\,\mathrm{erf}^{-1}\{b+U(1-b)\}$ with $b=\mathrm{erf}(-\nu/\tau)$ and $U\sim\mathcal U(0,1)$, as in their simulator, which is a normal with mean $\nu$ and standard deviation $\tau/\sqrt2$ truncated to $[0,\infty)$. The HF run has $T=300$; the coupled LF run has $T=50$, with the first 50 pairs of uniforms of the HF run and the same uniform for the reading.

\ifdefined\golddetail
\emph{Gold standard.} NLE estimates the HF likelihood, so a test case is a parameter $\theta^\star$ drawn from the prior, and the target is $\ph(x\mid\theta^\star)$, the density of one HF reading at $\theta^\star$. The gold draws are exact: $x_1,\dots,x_{2000}$ are the readings of 2000 independent HF runs at $\theta^\star$. Their density has no closed form, because the reading depends on the final state $u_T$ of a random path of $T=300$ steps. Given $u_T$, however, the reading is $\mathrm{TN}(\nu,\tau)$ with $\nu=\mu+u_T$ and $\tau=\mu\sigma/u_T^{\gamma}$, a normal with mean $\nu$ and standard deviation $\tau/\sqrt2$ truncated to $[0,\infty)$, whose density is
\[
f(x\mid u_T,\theta)=\frac{\exp\{-(x-\nu)^2/\tau^2\}}{\sqrt\pi\,\tau\,\Phi(\sqrt2\,\nu/\tau)},\qquad x>0 .
\]
The likelihood averages this density over the final state,
\[
\ph(x\mid\theta^\star)=\int f(x\mid u_T,\theta^\star)\,p(u_T\mid\theta^\star)\,du_T ,
\]
and we estimate it by simulating $2\times10^4$ further HF paths at $\theta^\star$, independent of the gold draws, with final states $u_T^{(1)},\dots,u_T^{(20000)}$:
\[
\hat p(x\mid\theta^\star)=\frac1{20000}\sum_{l=1}^{20000}f\big(x\mid u_T^{(l)},\theta^\star\big).
\]
This estimate is unbiased for the density at every $x$. The gold log density of draw $x_i$ is
$\log\hat p(x_i\mid\theta^\star)$, and its Monte Carlo error is the only approximation in this gold standard: the two halves of the final states give mean gold log densities over the draws that differ by at most $2.8\times10^{-3}$, and, for six test parameters, $\hat p$ integrates to one within $8.1\times10^{-5}$ and a Kolmogorov--Smirnov test of the gold draws against its distribution function gives $p$-values of at least 0.04. Because the simulator clamps readings at 2000, the reading has an atom there that no density can represent, so a test parameter is redrawn from the prior whenever any of its HF readings reaches 0 or 2000 (6 redraws over the 50 test parameters).
\else
\emph{Gold standard.} The target is the likelihood $\ph(x\mid\theta^\star)$ at a test parameter $\theta^\star$. The 2000 gold draws are exact: the readings of 2000 HF runs at $\theta^\star$. Their density has no closed form, so the gold log density at each draw is estimated via a Monte Carlo average of $f(x\mid u_T,\theta^\star)$, the truncated normal density of the reading given the final state $u_T$, over the final states of $2\times10^4$ independent HF paths. Test parameters whose readings reach 0 or the clamp are redrawn (6 redraws over the 50 test parameters).
\fi

\paragraph{Replicates and test sets.} A replicate holds 1000 coupled runs and $10^4$ independent LF runs; a budget uses the first $\nhf$ coupled runs. Replicates and test cases are simulated independently.

\section{Methods and settings}\label{app:methods}

\Cref{tab:methods} lists the methods, their training data and the objective each minimises, and \cref{tab:config}
collects the settings. A coupled pair is an HF run and the LF run of the same parameter driven by the same random numbers.

\begin{table}[h]
\centering\small\renewcommand{\arraystretch}{1.2}
\caption{The methods compared and the objective each minimises. $q_\phi$ is the network of the example, a posterior
$q_\phi(\theta\mid x)$; for the toggle switch it is a likelihood $q_\phi(x\mid\theta)$, and $\theta$ and $x$ exchange
roles in every objective.}
\label{tab:methods}
\begin{tabular}{@{}>{\raggedright\arraybackslash}p{0.2\textwidth}>{\raggedright\arraybackslash}p{0.27\textwidth}>{\raggedright\arraybackslash}p{0.47\textwidth}@{}}
\toprule
Method & Training data & Objective \\\midrule
NPE (low) & the $\nlf+\nhf$ LF runs & $-\frac1{\nlf+\nhf}\sum_i\log q_\phi(\theta_i\mid x_{\mathrm L,i})$ \\
NPE (high) & the $\nhf$ HF runs & $-\frac1{\nhf}\sum_j\log q_\phi(\theta_j\mid x_{\mathrm H,j})$ \\
ML-NPE \citep{hikida2026multilevel} & the $\nlf$ LF runs and the $\nhf$ coupled pairs & the multilevel loss $\hat L(\phi)$ of
\eqref{eq:mlmc}, with the gradient adjustments of their Algorithm~1 \\
TL-NPE \citep[MF-NPE in][]{krouglova2026multifidelity} & the $\nlf+\nhf$ LF runs, then the $\nhf$ HF runs & the
NPE (low) objective, then the NPE (high) objective, starting from the weights of the first stage \\
SRC-GP, SRC-NPE (ours) & the $\nhf$ coupled pairs, then the $\nlf+\nhf$ LF runs & stage 1: the residual model, by the
marginal likelihood of the Gaussian process (SRC-NPE: and the likelihood of the flow on the whitened leave-one-out
residuals); stage 2: the NPE (high) objective on the synthetic pairs $(\theta_i,x_{\mathrm L,i}+\Delta_{x,i}^\ast)$ \\
HF Surrogate & the $\nhf$ HF runs, then the parameters of the $\nlf+\nhf$ LF runs & the Gaussian process of SRC-GP
fitted to $\xh$ given $\theta$ alone, then the NPE (high) objective on its draws \\\bottomrule
\end{tabular}
\end{table}

\paragraph{The competing methods.} \Cref{alg:baselines} gives NPE (low), NPE (high), TL-NPE and ML-NPE. ML-NPE
minimises the multilevel loss of \citet{hikida2026multilevel},
\begin{equation}\label{eq:mlmc}
\hat L(\phi)=\frac1{\nlf}\sum_{i=1}^{\nlf}-\log q_\phi(\theta_i\mid x_{\mathrm L,i})
+\frac1{\nhf}\sum_{j=1}^{\nhf}\big\{-\log q_\phi(\theta_j\mid x_{\mathrm H,j})+\log q_\phi(\theta_j\mid x_{\mathrm L,j})\big\},
\end{equation}
an unbiased estimate of the HF loss $-\E\log q_\phi(\theta\mid\xh)$ for every $\phi$. Since the coupled runs of a pair share their random numbers, their terms are close and the second sum (the bias-correction term) has a small variance. The gradient rescaling and projection in \cref{alg:baselines} are those of Algorithm~1 of \citet{hikida2026multilevel}, and the standardisation is that of their implementation; TL-NPE is the MF-NPE of \citet{krouglova2026multifidelity} as
run by \citet{hikida2026multilevel}.

\begin{algorithm}[!t]
\small
\caption{The competing methods; for the toggle switch, $\theta$ and $x$ exchange roles}\label{alg:baselines}
\begin{algorithmic}[1]
\Require LF runs $\mathcal D_{\mathrm L}=\{(\theta_i,x_{\mathrm L,i})\}_{i=1}^{\nlf}\cup\{(\theta_j,x_{\mathrm L,j})\}_{j=1}^{\nhf}$, the
independent ones and those of the coupled pairs; HF runs $\mathcal D_{\mathrm H}=\{(\theta_j,x_{\mathrm H,j})\}_{j=1}^{\nhf}$;
settings of \cref{tab:config}
\Ensure posterior approximation $q_\phi(\theta\mid x_{\mathrm{obs}})$ of each method
\Procedure{NPE}{$\mathcal D$, $\phi_0$}
\Input{simulated pairs $\mathcal D=\{(\theta_k,x_k)\}_{k=1}^{n}$; initial weights $\phi_0$}
\Output{trained weights $\phi$, with the standardisation for $x_{\mathrm{obs}}$}
\State Split $\mathcal D$ at random into 80\% training and 20\% validation pairs
\State Standardise each part with its own mean and standard deviation; store those of the training part for $x_{\mathrm{obs}}$
\State Initialise the network at $\phi\leftarrow\phi_0$
\Repeat
\State Take a full-batch Adam step on the loss $-\frac1n\sum_k\log q_\phi(\theta_k\mid x_k)$ over the training pairs
\State Compute the same loss on the validation pairs
\Until{the validation loss has not decreased for 20 epochs}
\State \Return the weights $\phi$ with the smallest validation loss
\EndProcedure
\Procedure{NPE-Low}{$\mathcal D_{\mathrm L}$}
\Input{LF runs $\mathcal D_{\mathrm L}$} \Output{NPE (low), trained on LF runs only}
\State Train from random weights on the LF runs: $\phi\leftarrow\Call{NPE}{\mathcal D_{\mathrm L},\ \text{random}}$
\State \Return $\phi$
\EndProcedure
\Procedure{NPE-High}{$\mathcal D_{\mathrm H}$}
\Input{HF runs $\mathcal D_{\mathrm H}$} \Output{NPE (high), trained on HF runs only}
\State Train from random weights on the HF runs: $\phi\leftarrow\Call{NPE}{\mathcal D_{\mathrm H},\ \text{random}}$
\State \Return $\phi$
\EndProcedure
\Procedure{TL-NPE}{$\mathcal D_{\mathrm L}$, $\mathcal D_{\mathrm H}$}
\Input{LF runs $\mathcal D_{\mathrm L}$; HF runs $\mathcal D_{\mathrm H}$} \Output{TL-NPE, pre-trained on LF runs and fine-tuned on HF runs}
\State Pre-train from random weights on the abundant LF runs: $\phi_{\mathrm L}\leftarrow\Call{NPE}{\mathcal D_{\mathrm L},\ \text{random}}$
\State Fine-tune all the weights on the scarce HF runs, starting from $\phi_{\mathrm L}$; the standardisation is
re-estimated on $\mathcal D_{\mathrm H}$: $\phi\leftarrow\Call{NPE}{\mathcal D_{\mathrm H},\ \phi_{\mathrm L}}$
\State \Return $\phi$
\EndProcedure
\Procedure{ML-NPE}{$\{(\theta_i,x_{\mathrm L,i})\}_{i=1}^{\nlf}$, $\{(\theta_j,x_{\mathrm L,j},x_{\mathrm H,j})\}_{j=1}^{\nhf}$}
\Input{independent LF runs; coupled pairs} \Output{ML-NPE, trained on the multilevel loss \eqref{eq:mlmc}
(\cref{app:hikida}: no hold-out, fixed number of epochs)}
\State Hold out 20\% of the independent LF runs and of the pairs, keeping each pair together
\State Standardise $\{(\theta_i,x_{\mathrm L,i})\}$, $\{(\theta_j,x_{\mathrm L,j})\}$ and $\{(\theta_j,x_{\mathrm H,j})\}$ separately; store
the HF ones for $x_{\mathrm{obs}}$
\State Initialise the network at random weights $\phi$
\Repeat
\State Gradient of the LF term: $g_0\leftarrow\nabla_\phi\frac1{\nlf}\sum_i-\log q_\phi(\theta_i\mid x_{\mathrm L,i})$
\State Gradients of the HF and LF parts of the correction term:
$g_{\mathrm H}\leftarrow\nabla_\phi\frac1{\nhf}\sum_j-\log q_\phi(\theta_j\mid x_{\mathrm H,j})$,
$g_{\mathrm L}\leftarrow\nabla_\phi\frac1{\nhf}\sum_j\log q_\phi(\theta_j\mid x_{\mathrm L,j})$
\State Rescale the LF part to the norm of the HF part: $g_c\leftarrow g_{\mathrm H}+g_{\mathrm L}\,\|g_{\mathrm H}\|/\|g_{\mathrm L}\|$
\If{$g_0^\top g_c<0$, that is, the two gradients conflict}
\State Project each onto the normal plane of the other:
$(g_0,g_c)\leftarrow\big(g_0-\frac{g_0^\top g_c}{\|g_c\|^2}\,g_c,\ g_c-\frac{g_0^\top g_c}{\|g_0\|^2}\,g_0\big)$
\EndIf
\State Take a full-batch Adam step with the gradient $g_0+g_c$
\State Compute the multilevel loss \eqref{eq:mlmc} on the held-out runs
\Until{the held-out loss has not decreased for 20 epochs}
\State \Return the weights $\phi$ with the smallest held-out loss
\EndProcedure
\end{algorithmic}
\end{algorithm}

\paragraph{SRC.} SRC-GP and SRC-NPE fit the residual models of \cref{sec:residual} to the $\nhf$ pairs as in
\cref{alg:residual}, draw one residual for each of the $\nlf+\nhf$ LF runs, and train the network on the synthetic runs as NPE (high) is trained on HF runs. The Gaussian process is fitted with scikit-learn, and its leave-one-out residuals are available in closed form \citep{rasmussen2006gaussian}; the linear part of the kernel lets the mean capture residuals that are close to linear in $u$. The flow is a \texttt{zuko} MAF; for the scalar toggle-switch reading, where an affine flow would be Gaussian, an MDN replaces it. Nothing in SRC is tuned. HF Surrogate fits the same Gaussian process, with the same kernel, median heuristic and Ledoit--Wolf covariance, to the HF runs given $\theta$ alone, draws one synthetic HF output at the parameter of each of the $\nlf+\nhf$ LF runs, and trains the same network with the same settings (\cref{tab:config}): it is SRC-GP without the LF run.

\begin{algorithm}[!t]
\small
\caption{The residual models of SRC: SRC-GP and SRC-NPE}\label{alg:residual}
\begin{algorithmic}[1]
\Require coupled pairs $\mathcal P=\{(\theta_j,x_{\mathrm L,j},x_{\mathrm H,j})\}_{j=1}^{\nhf}$; prior box $[\mathrm{lo},\mathrm{hi}]$;
settings of \cref{tab:config}
\Ensure residual model $q_\psi(\Delta_x\mid\xl,\theta)$ of SRC-GP or SRC-NPE
\Procedure{SRC-GP}{$\mathcal P$}
\Input{coupled pairs $\mathcal P$} \Output{GP mean $h$, Cholesky factor $C$ of the residual covariance, leave-one-out residuals $r$}
\For{$j=1,\dots,\nhf$}
\State Compute residual $\Delta_{x,j}\leftarrow x_{\mathrm H,j}-x_{\mathrm L,j}$ and features
$u_j\leftarrow\big((x_{\mathrm L,j}-\bar x_{\mathrm L})/s_{\mathrm L},\ 2(\theta_j-\mathrm{lo})/(\mathrm{hi}-\mathrm{lo})-1\big)$
\State Standardise $y_{jk}\leftarrow(\Delta_{x,jk}-\bar\Delta_{x,k})/s_k$ for every coordinate $k$
\EndFor
\State $\ell^2\leftarrow\operatorname{median}_{j<l}\|u_j-u_l\|^2/2$ \Comment{median heuristic}
\State $\kappa_c(u,u')=c_1\exp\big(-\|u-u'\|^2/2\ell^2\big)+c_2\,(1+u^\top u')+c_3\,\mathbf 1\{u=u'\}$
\State $\hat c\leftarrow\arg\max_c\sum_k\log\mathcal N(y_{\cdot k}\mid0,K_c)$, \ $K_c=[\kappa_c(u_j,u_l)]_{jl}$ \Comment{marginal likelihood}
\State $\lambda\leftarrow K_{\hat c}^{-1}y$, \ $r_{jk}\leftarrow s_k\,\lambda_{jk}/[K_{\hat c}^{-1}]_{jj}$ \Comment{leave-one-out residuals}
\State $S\leftarrow$ Ledoit--Wolf covariance of $r$, computed on standardised coordinates and rescaled, \ $C\leftarrow\operatorname{chol}(S)$
\State $h(u)_k=\bar\Delta_{x,k}+s_k\sum_j \kappa^\star(u,u_j)\,\lambda_{jk}$ \Comment{GP mean; $\kappa^\star$: $\kappa_{\hat c}$ without $c_3$}
\State \Return $h$, $C$, $r$
\EndProcedure
\Procedure{SRC-NPE}{$\mathcal P$}
\Input{coupled pairs $\mathcal P$} \Output{GP mean $h$, factor $C$, density $q_\xi$ of the whitened residuals}
\State $(h,C,r)\leftarrow$ \Call{SRC-GP}{$\mathcal P$}
\State Train NCDE $q_\xi(w\mid u)$ on $\{(C^{-1}r_j,u_j)\}_{j=1}^{\nhf}$, started at (MDN: close to) $\mathcal N(0,I_{d_x})$
\State \Return $h$, $C$, $q_\xi$
\EndProcedure
\Procedure{SampleResidual}{$\xl$, $\theta$}
\Input{LF run $(\xl,\theta)$; fitted $h$, $C$ (and $q_\xi$)} \Output{synthetic residual $\Delta_x^*\sim q_\psi(\cdot\mid\xl,\theta)$}
\State Compute features $u$ of $(\xl,\theta)$ as for the pairs
\State Draw $w\sim\mathcal N(0,I_{d_x})$ (SRC-GP) or $w\sim q_\xi(\cdot\mid u)$ (SRC-NPE)
\State \Return $\Delta_x^*\leftarrow h(u)+C\,w$
\EndProcedure
\end{algorithmic}
\end{algorithm}

\paragraph{Networks and training.} The posterior network of OU is the neural spline flow \citep{durkan2019neural} of \citet{hikida2026multilevel}: per layer, a rational-quadratic coupling transform with linear tails and an MLP conditioner (ReLU, 10\% dropout), followed by an LU-linear layer. The likelihood network of the toggle switch is their Gaussian mixture density network: a ReLU MLP on the standardised condition, followed by linear maps to the weights, means and precision factors of the components, as in the \texttt{pyknos} implementation they use. Every posterior or likelihood network is trained as in \cref{alg:baselines}, with the settings of \cref{tab:config}. Everything runs on CPUs, one training run per core: the whole study takes about one day on six
cores of an Apple M6 computer.

\begin{table}[t]
\centering\small\renewcommand{\arraystretch}{1.2}
\caption{Settings of every network. The posterior and likelihood networks are those of
\citet{hikida2026multilevel} and are shared by all methods, including the second stage of SRC; the last rows give the settings common to all examples and those of SRC's residual models. NSF: neural spline flow; MDN: Gaussian mixture density network; MAF: masked autoregressive flow.}
\label{tab:config}
\begin{tabular}{@{}>{\raggedright\arraybackslash}p{0.17\textwidth}>{\raggedright\arraybackslash}p{0.36\textwidth}>{\raggedright\arraybackslash}p{0.36\textwidth}@{}}\toprule
 & OU & toggle switch \\\midrule
Network & NSF, 2 coupling layers & MDN, 2 components \\
Bins, tail bound & 2, 2 & -- \\
Conditioner & MLP 32, ReLU, dropout 0.1 & MLP $20\times20$, ReLU \\
Early stopping, at most & 5000 epochs & 10\,000 epochs \\\midrule
All examples & \multicolumn{2}{p{0.73\textwidth}@{}}{full-batch Adam, learning rate $10^{-4}$, $\beta=(0.85,0.999)$,
gradient clipping at 5; early stopping: 80/20 split, patience 20, best weights} \\
SRC-GP & \multicolumn{2}{p{0.73\textwidth}@{}}{kernel $\kappa_c$ of \cref{alg:residual}; $\ell$ by the median heuristic,
amplitudes and noise by marginal likelihood; $S$: Ledoit--Wolf estimate from the standardised leave-one-out residuals, rescaled} \\
SRC-NPE & \multicolumn{2}{p{0.73\textwidth}@{}}{the mean of SRC-GP plus a MAF with 2 affine layers of width $32\times32$
(toggle switch: MDN, 5 components, $32\times32$); full-batch Adam, learning rate $10^{-3}$, gradient clipping at 5;
early stopping on 20\% of the pairs, patience 20, at most 2000 epochs} \\\bottomrule
\end{tabular}
\end{table}

\section{Evaluation metric}\label{app:metrics}

For a test observation $x^\star$, we draw $\theta_1,\dots,\theta_{2000}$ from the gold standard of the posterior
$p(\theta\mid x^\star)$ and estimate the KL divergence $\KL\{p(\cdot\mid x^\star)\,\|\,q(\cdot\mid x^\star)\}$ by
$\frac1{2000}\sum_i\{\log p(\theta_i\mid x^\star)-\log q(\theta_i\mid x^\star)\}$, using the normalised log density of the gold standard (the grid for OU; \cref{app:examples}). For the toggle switch, the target is the likelihood, so each test case is a parameter $\theta^\star$ drawn from the prior rather than an observation: we draw $x_1,\dots,x_{2000}$ from the HF simulator at $\theta^\star$ and estimate $\KL\{\ph(\cdot\mid\theta^\star)\,\|\,q(\cdot\mid\theta^\star)\}$ in the same way, with the Monte Carlo log density of \cref{app:examples} in place of $\log p$. Each replicate is summarised by the mean KL divergence over the 50 test cases of its example.

\section{ML-NPE with a fixed number of epochs}\label{app:hikida}

\citet{hikida2026multilevel} train ML-NPE for a fixed number of epochs on all of its runs, without a validation split (500 epochs on OU and $10^4$ on the toggle switch), and the other methods with early stopping. In the
main text, every method, including ML-NPE, uses the same early-stopping rule on a validation split
(\cref{app:methods}). For reference, \cref{tab:mlstop} reports ML-NPE with $\nlf=10^4$ under three stopping rules: early stopping, their fixed number of epochs (fixed), and twice that number with the same seed (fixed, $2\times$). Neither rule is better throughout. By median KL divergence (\cref{tab:mlstop}), the fixed number of epochs is more accurate than early stopping on OU with 10 and 30 HF runs and on the toggle switch with 300 and 1000, and less accurate otherwise; on the toggle switch with up to 100 HF runs it overfits the few HF runs. Twice as many epochs give a lower median than early stopping on OU with up to 100 HF runs and on the toggle switch with 1000.

\begin{table}[h]
\centering\small\setlength{\tabcolsep}{5pt}
\caption{ML-NPE under three stopping rules with $\nlf=10^4$ LF runs: median KL divergence over 20 replicates, with
the interquartile range below; bold: the smallest median of the three in each column.}
\label{tab:mlstop}
\begin{tabular}{@{}llccccc@{}}\toprule
Example & Stopping rule & $\nhf=10$ & $\nhf=30$ & $\nhf=100$ & $\nhf=300$ & $\nhf=1000$ \\\midrule
OU & early stopping & 2.83 & 1.91 & 1.54 & \textbf{1.23} & \textbf{0.91} \\[-3pt]
 & & \scriptsize 1.12 & \scriptsize 0.29 & \scriptsize 0.16 & \scriptsize 0.12 & \scriptsize 0.08 \\[1pt]
 & fixed & 2.37 & 1.90 & 1.76 & 1.62 & 1.58 \\[-3pt]
 & & \scriptsize 0.35 & \scriptsize 0.10 & \scriptsize 0.11 & \scriptsize 0.07 & \scriptsize 0.10 \\[1pt]
 & fixed, 2$\times$ & \textbf{2.33} & \textbf{1.75} & \textbf{1.51} & 1.33 & 1.22 \\[-3pt]
 & & \scriptsize 0.39 & \scriptsize 0.17 & \scriptsize 0.15 & \scriptsize 0.06 & \scriptsize 0.05 \\[1pt]
\midrule
toggle switch & early stopping & \textbf{3.09} & \textbf{1.90} & \textbf{1.43} & 1.01 & 0.88 \\[-3pt]
 & & \scriptsize 3.87 & \scriptsize 1.56 & \scriptsize 0.36 & \scriptsize 0.42 & \scriptsize 0.25 \\[1pt]
 & fixed & 7.21 & 6.71 & 2.05 & \textbf{0.99} & \textbf{0.70} \\[-3pt]
 & & \scriptsize 17.66 & \scriptsize 16.31 & \scriptsize 1.90 & \scriptsize 0.62 & \scriptsize 0.22 \\[1pt]
 & fixed, 2$\times$ & 13.73 & 8.59 & 3.04 & 1.02 & 0.74 \\[-3pt]
 & & \scriptsize 50.41 & \scriptsize 178.09 & \scriptsize 5.56 & \scriptsize 0.51 & \scriptsize 0.36 \\[1pt]
\bottomrule\end{tabular}

\end{table}

\end{document}